\documentclass[11pt,a4paper]{article}

\usepackage[T1]{fontenc}
\usepackage[utf8]{inputenc} 
\usepackage{graphicx}
\usepackage{amsmath,amssymb}
\usepackage{cite}
\usepackage[colorlinks=true,linkcolor=blue,citecolor=blue,urlcolor=blue]{hyperref}
\usepackage{orcidlink}
\usepackage{QCDEX2026}

\begin{document}

\noindent\includegraphics[width=0.4\textwidth]{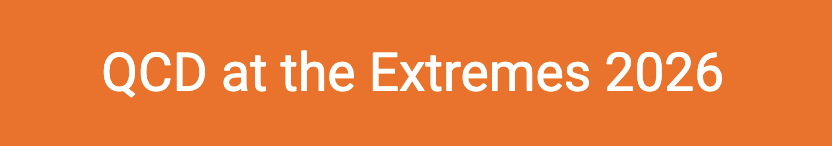}\par
\vspace{0.6em}
\begin{center}
  {\LARGE\bfseries Heavy-Quark Structure Functions in $k_t$-Factorization: The Role of Running-Coupling Consistency \par}
  \vspace{0.8em}
  {\large
    Naeimeh Olanj$^{1,*}$\orcidlink{0000-0003-3810-3665}\par}
  \vspace{0.5em}
  {\small
    $^{1}$ Department of Physics, Faculty of Science, Bu-Ali Sina University, 65178, Hamedan, Iran\par}
  \vspace{0.35em}
  {\small $^{*}$Speaker and Corresponding author: \href{mailto:n\_ olanj@basu.ac.ir}{n\_ olanj@basu.ac.ir}\par}
  \vspace{0.35em}
  {\small\itshape refereed by the conveners of QCDEX2026\par}
\end{center}
\vspace{0.5em}

\begin{abstract}
Heavy-flavor structure functions provide a valuable testing ground for the study of QCD
dynamics and the proton structure at small Bjorken $x$. In this work, the beauty structure
function and the reduced beauty cross section are investigated within the $k_t$-factorization
framework using unintegrated parton distribution functions (UPDFs) generated through the
Kimber--Martin--Ryskin (KMR) and Martin--Ryskin--Watt (MRW) approaches. The MMHT2014
parton distribution functions are employed as input distributions, and the angular-ordering
constraint is implemented in constructing the UPDFs. Initial calculations performed with
$\Lambda_{\mathrm{QCD}}=200\,\mathrm{MeV}$ and $n_f=5$ lead to an overestimation of the
available experimental data and theoretical predictions. We demonstrate that maintaining
consistency between the value of $\alpha_s(M_Z^2)$ used in the construction of the KMR and
MRW UPDFs and that employed in the input PDF fits, namely
$\alpha_{s,\mathrm{LO}}(M_Z^2)=0.135$ and
$\alpha_{s,\mathrm{NLO}}(M_Z^2)=0.118$, removes the previously observed overestimation
and leads to a significantly improved description of the data.

The main emphasis is placed on the beauty observables and on the impact of this
order-matching procedure. An updated analysis of the charm content of the proton is
included as a complementary check. Both KMR and MRW give an overall satisfactory
description of the available charm measurements, with the KMR results showing better
agreement with the data over a broad kinematic range. These results underline the
importance of consistent QCD inputs in $k_t$-factorization calculations.
\end{abstract}

\noindent\textbf{Keywords:} Heavy-quark structure functions; $k_t$-factorization;
strong coupling constant; unintegrated parton distribution functions; KMR; MRW.

\section{Introduction}
Heavy-flavor production in deep-inelastic scattering (DIS) provides an important
testing ground for perturbative quantum chromodynamics (QCD) and for studies of the
partonic structure of the proton, particularly at small Bjorken $x$. Charm and beauty
contributions to the proton structure functions are sensitive to the gluon content of
the proton and therefore provide useful constraints on the gluon distribution.

In the conventional collinear-factorization framework, the parton distributions depend
on the longitudinal momentum fraction $x$ and the factorization scale. At small $x$,
however, the transverse momentum of the incoming partons can play an important role.
The $k_t$-factorization framework accounts for this transverse momentum through
unintegrated parton distribution functions (UPDFs), which depend on both $x$ and
the parton transverse momentum $k_t$.

The Kimber--Martin--Ryskin (KMR) and Martin--Ryskin--Watt (MRW) prescriptions provide
practical methods for constructing UPDFs from conventional, integrated parton
distribution functions (PDFs). These approaches are based on DGLAP evolution and
incorporate the effects of the last evolution step and the Sudakov form factor.
The angular-ordering constraint (AOC) is an essential ingredient in the KMR
construction and is also implemented, with a different prescription, in the MRW
approach~\cite{Martin2010}.

The charm content of the proton in the KMR and MRW frameworks has been investigated
in earlier work~\cite{OlanjModarres2020}, while the beauty contribution has also been
studied using these UPDFs~\cite{Olanj2024}. More recently, an updated analysis of
the proton heavy-quark content has been reported~\cite{Olanj2026}. The present
study focuses in particular on the consistency between the perturbative order of
the input PDFs and the strong coupling constant $\alpha_s$ used to construct the
UPDFs. This consistency is important because the MMHT2014 LO and NLO PDF sets
are associated with different reference values of the strong coupling.

The primary objective of this contribution is to reassess the beauty structure
function and reduced beauty cross section, focusing on the effect of matching the
running coupling to the perturbative order of the input PDFs. The charm analysis is
retained as a complementary part of the study. Predictions from the KMR and MRW
prescriptions are compared with the available HERA measurements and theoretical results.

\section{Formalism and methods}
In the $k_t$-factorization framework, the transverse momentum of the initial-state partons is explicitly considered. Therefore, unintegrated parton distribution functions (UPDFs), which depend on the longitudinal momentum fraction $x$, transverse momentum $k_t$, and hard scale $\mu$, are required. In this work, the UPDFs are constructed using the Kimber--Martin--Ryskin (KMR) and Martin--Ryskin--Watt (MRW) prescriptions, based on the MMHT2014 collinear PDFs.

The KMR approach generates the transverse momentum through the last step of DGLAP evolution and imposes the angular-ordering constraint (AOC) to regulate soft-gluon emissions. Its general expression is

\begin{equation}
f_a(x,k_t^2,\mu^2)=
T_a(k_t^2,\mu^2)
\frac{\alpha_s(k_t^2)}{2\pi}
\sum_b \int_x^{z_{\max}} dz\,
P_{ab}(z)\,
b\left(\frac{x}{z},k_t^2\right),
\end{equation}

where $P_{ab}(z)$ denotes the splitting functions and
$T_a(k_t^2,\mu^2)$ is the Sudakov form factor, describing the probability of no resolvable emission between the scales $k_t$ and $\mu$. The angular-ordering condition is implemented through

\begin{equation}
z_{\max}=\frac{\mu}{\mu+k_t}.
\end{equation}

In the $MRW$ approach, the $UPDF$ is calculated up to the $NLO$ level. The procedure is largely similar to the $KMR$ approach, with the key difference that the angular
ordering is imposed only to the terms in which the splitting functions
are singular, i.e., the terms which include $P_{qq}$ and $P_{gg}$. Also, this approach use both the $NLO$ contributions of the splitting
functions and $PDF$, as following: 
\begin{eqnarray}
f_{a}(x,k_{t}^2,\mu^{2})=\int_x^{1}dz
T_a(k^{2},\mu^{2})\frac{\alpha_s({k}^2)}{2\pi}
\sum_{b=q,g}P_{ab}^{(0+1)}(z)\,b\left(\frac{x}{z} , {k}^2
\right)\Theta(\mu^{2}-k^{2}),
 \label{eq:10}
\end{eqnarray}
where
\begin{eqnarray}
T_a(k^{2},\mu^{2})=\exp\Bigg(-\int_{k^2}^{\mu^2}\frac{\alpha_s({\kappa}^2)}{2\pi}\frac{{d\kappa}^{2}}{{\kappa}^{2}}
 \sum_{b=q,g}\int_0^{1}d\zeta \zeta
P_{ba}^{(0+1)}(\zeta)\Bigg).
 \label{eq:12}
\end{eqnarray}
According to condition $k^{2}<\mu^{2}$, it is clear that the $MRW$ approach exhibits a closer consistency with the requirements of the $DGLAP$ evolution equations, in contrast to the $KMR$ approach. 

An important aspect of the present analysis is the consistency between the running coupling and the perturbative order of the input PDFs. Accordingly, the values
\begin{equation}
\alpha_s^{\mathrm{LO}}(M_Z^2)=0.135,
\qquad
\alpha_s^{\mathrm{NLO}}(M_Z^2)=0.118
\end{equation}
are adopted for the corresponding PDF sets. The resulting KMR and MRW UPDFs are then used to calculate the beauty and charm structure functions within the $k_t$-factorization framework.

The heavy-quark structure functions are obtained from the convolution of the appropriate off-shell coefficient functions with the unintegrated gluon distribution. At small $x$, the dominant mechanism is photon--gluon fusion, $\gamma^*g^*\to Q\bar Q$. The virtuality and transverse momentum of the incoming gluon are retained in the hard subprocess. The heavy-quark mass suppresses contributions from the region close to threshold and is included in the scale choice used in the numerical calculation. This setup makes the predictions sensitive to both the shape and normalization of the gluon UPDF.

The reduced heavy-quark cross section is defined by
\begin{equation}
\sigma_{\rm red}^{Q\bar Q}(x,Q^2)=F_2^{Q\bar Q}(x,Q^2)-\frac{y^2}{1+(1-y)^2}F_L^{Q\bar Q}(x,Q^2),\qquad Q=c,b,
\label{eq:red}
\end{equation}
where $y=Q^2/(xs)$ and $s$ is the squared centre-of-mass energy. The coefficient multiplying $F_L^{Q\bar Q}$ accounts for the longitudinal contribution to the measured cross section; its weight depends on the inelasticity $y$. The scale entering the calculation is chosen as $\mu^2=k_t^2+\kappa_t^2+m_Q^2$, where $\kappa_t$ denotes the transverse momentum associated with the produced heavy-quark system. The lower transverse-momentum cutoff is set to $k_0\simeq1\,\mathrm{GeV}$ to exclude the region in which a perturbative UPDF treatment is not reliable.

The input distributions are MMHT2014 at LO for KMR and NLO for MRW. For the beauty analysis, $\Lambda_{\rm QCD}=200\,\mathrm{MeV}$ and $n_f=5$ are used as the reference setup. The coupling is also evaluated using its value at the $Z$-boson mass, with $\alpha_s^{\rm LO}(M_Z^2)=0.135$ for the LO fit and $\alpha_s^{\rm NLO}(M_Z^2)=0.118$ for the NLO fit. The purpose of this comparison is not simply to vary the coupling, but to ensure that the evolution and hard-scattering ingredients are normalized consistently with the perturbative order of the input PDF set. For the charm comparison, the earlier reference setup with $\Lambda_{\rm QCD}=300\,\mathrm{MeV}$ and $n_f=4$ is retained where indicated. The running heavy-quark masses are $m_c=1.27\,\mathrm{GeV}$ and $m_b=4.18\,\mathrm{GeV}$.

The numerical predictions are compared with the available HERA measurements and with the theoretical curves shown in the figures. The comparison is made as a function of $x$ and $Q^2$, allowing the normalization and the kinematic dependence of the calculated structure functions to be assessed separately. Particular care is taken to distinguish the effect of the UPDF prescription from that of the running-coupling choice, since both enter the gluon-initiated contribution.

\section{Results}

\begin{figure}[!htbp] 
\centering
\includegraphics[width=1.1\textwidth]{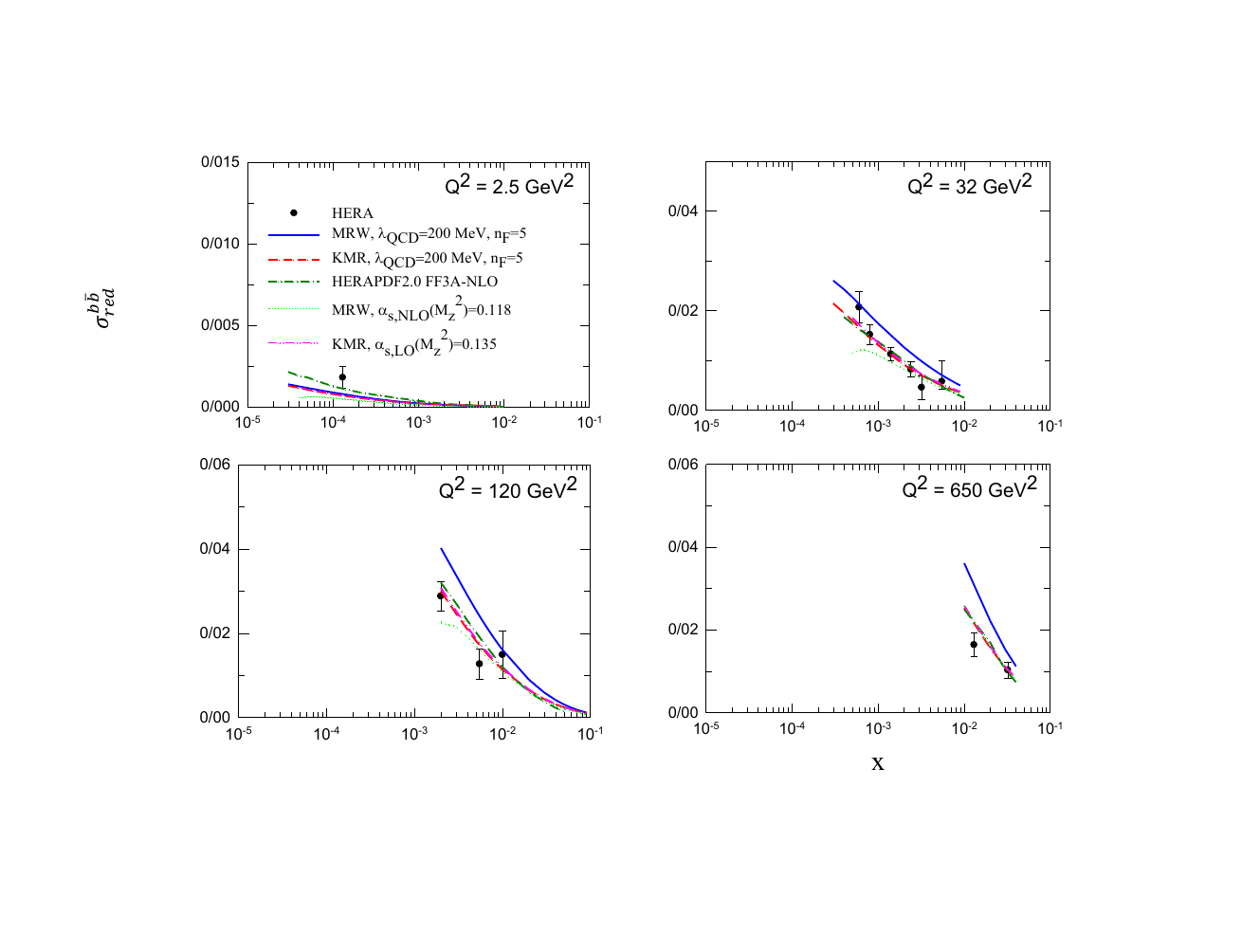}
\caption{Reduced beauty cross section as a function of Bjorken x for different values of  $Q^2$, compared with HERA measurements and
theoretical predictions.}
\label{fig:fig1}
\end{figure}

Figure~\ref{fig:fig1} presents the reduced beauty cross section as a function of Bjorken $x$ for different values of $Q^2$, calculated using the KMR and MRW approaches within the $k_t$-factorization framework. The initial predictions obtained with $\Lambda_{\rm QCD}=200\,\mathrm{MeV}$ and $n_f=5$ show an overestimation of the experimental data. This discrepancy cannot be attributed to the choice of the upper limit of transverse momentum integration. By adopting the coupling constants consistent with the MMHT2014 PDF fits, namely $\alpha_s^{\rm LO}(M_Z^2)=0.135$ for KMR and $\alpha_s^{\rm NLO}(M_Z^2)=0.118$ for MRW, the overestimation is eliminated. This result demonstrates the importance of consistency between the running coupling and the perturbative order of the input PDFs.

\begin{figure}[!htbp]
\centering
\includegraphics[width=1.1\textwidth]{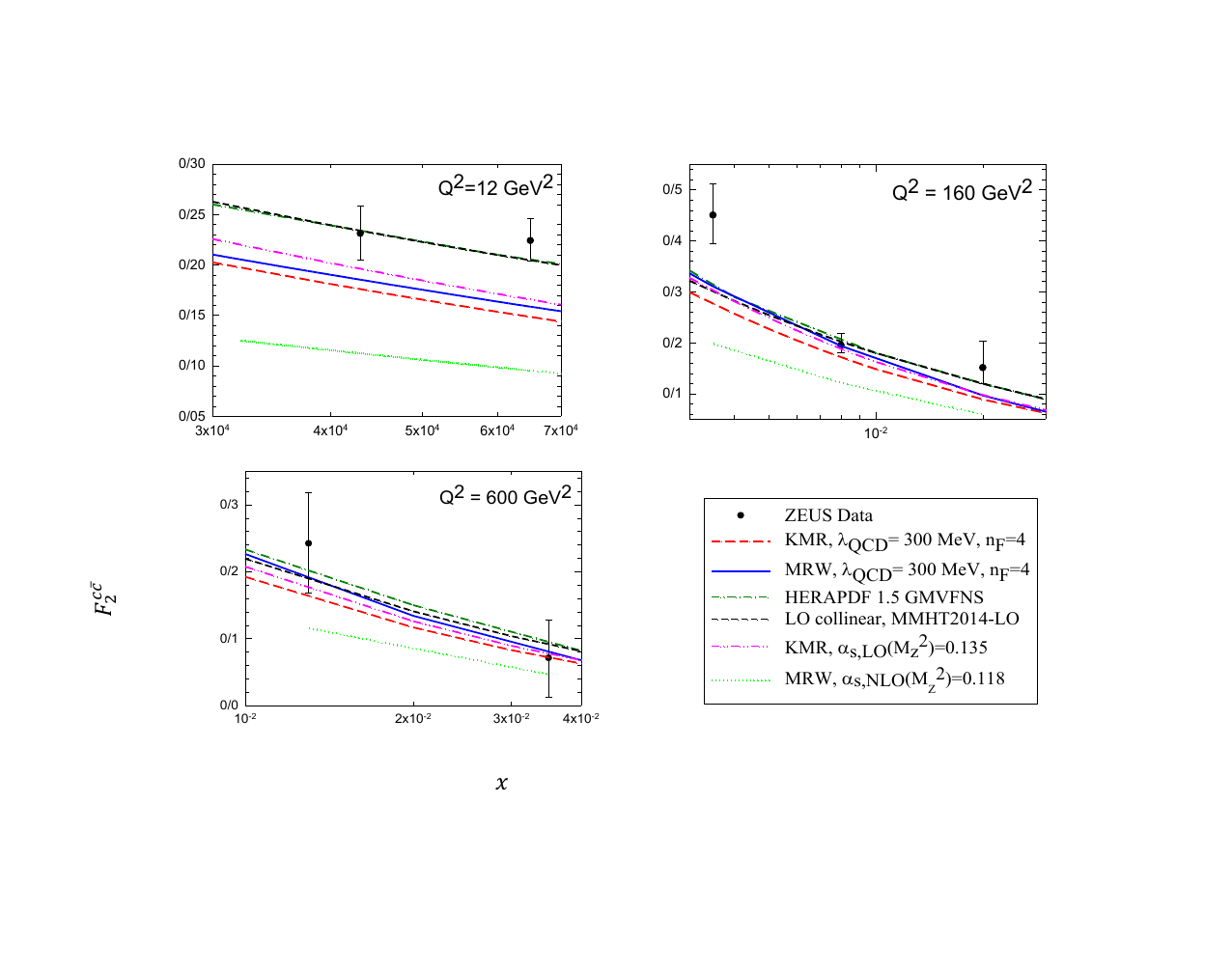}
\caption{Charm structure function results obtained with the KMR and MRW
prescriptions, compared with the available ZEUS data and the HERAPDF 1.5
GMVFNS prediction.}
\label{fig:fig2}
\end{figure}

Figure~\ref{fig:fig2} shows the charm structure function as a function of $x$ for different values of $Q^2$. The results obtained using the KMR and MRW approaches are compared with ZEUS measurements and other theoretical predictions. Both approaches provide reasonable agreement with the experimental data. However, the KMR predictions show significantly better agreement, particularly in the intermediate- and high-energy regions. This improvement confirms the importance of the coupling normalization in obtaining reliable predictions for the charm structure function.

\begin{figure}[!htbp] 
\centering
\includegraphics[width=1.1\textwidth]{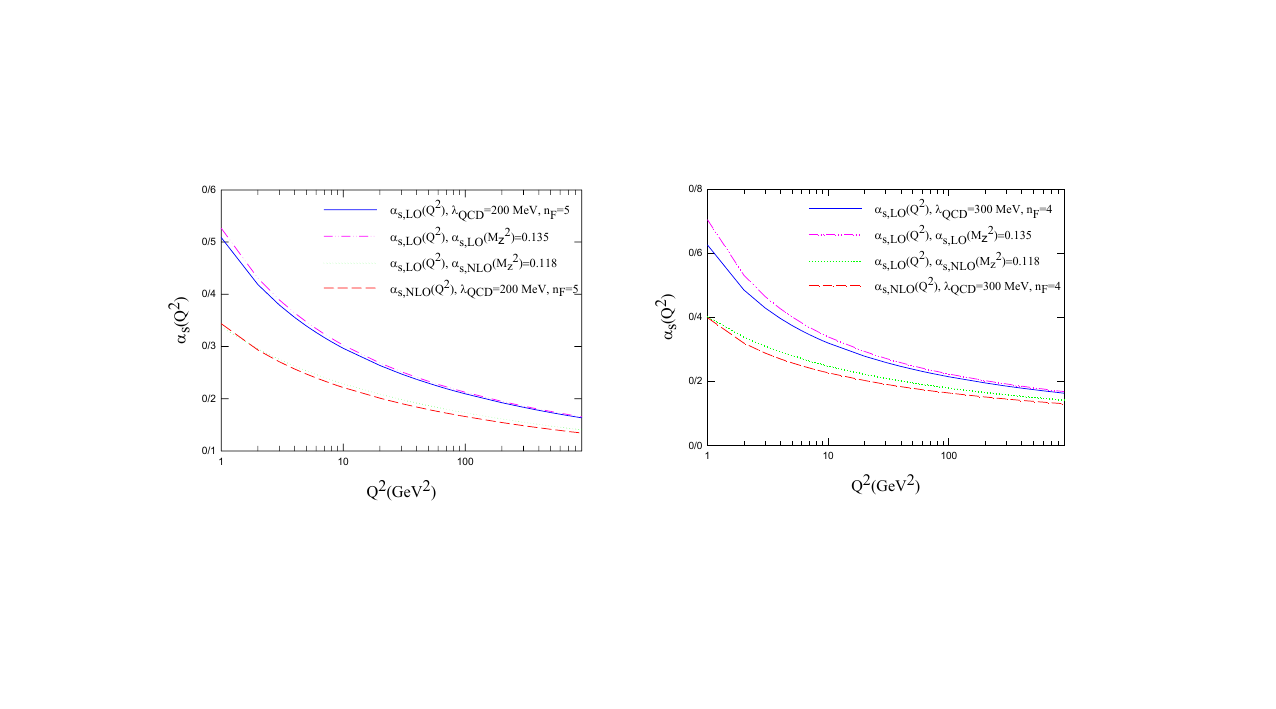}
\caption{LO and NLO running strong couplings as functions of $Q^2$. See the text for more explanations.}
\label{fig:fig3}
\end{figure}

Figure~\ref{fig:fig3} compares the LO and NLO running strong coupling constants as functions of $Q^2$, obtained using different parameter choices. In particular, the comparison highlights the difference between the coupling calculated in terms of $\Lambda_{\rm QCD}$ and that normalized at the reference scale $M_Z$. The corresponding MMHT2014 values, $\alpha_s^{\rm LO}(M_Z^2)=0.135$ and $\alpha_s^{\rm NLO}(M_Z^2)=0.118$, are also indicated. These values are used consistently with the LO and NLO input PDFs in the KMR and MRW approaches, respectively. This comparison emphasizes the importance of matching the running coupling to the perturbative order and normalization of the input PDF set, which is essential for obtaining reliable predictions for heavy-quark production.

\section{Summary and outlook}
The beauty and charm structure functions have been examined in $k_t$-factorization with KMR and MRW UPDFs constructed from MMHT2014 input distributions. The central finding is that the running coupling must be consistent with the perturbative order and the $\alpha_s(M_Z^2)$ value of the input PDF fit. Using $0.135$ for the LO input and $0.118$ for the NLO input removes the overestimation found in the initial beauty calculation and improves the description of the HERA measurements. The same consistency requirement has been applied to the updated charm analysis. Both prescriptions give a reasonable description of the available data, although KMR provides closer agreement over a broad kinematic range, particularly at intermediate and higher energies.

The comparison of the unintegrated and integrated distributions shows that the differences between KMR and MRW cannot be understood from the gluon density at a single transverse-momentum value alone. The shape of the UPDF and the normalization of the coupling both contribute to the final predictions. A consistent treatment of these ingredients is therefore necessary when using $k_t$-factorization for heavy-flavor observables. Further studies may examine the sensitivity to scale variations and to alternative PDF inputs, but the present results already establish the importance of perturbative-order consistency in the KMR and MRW implementations ~\cite{Olanj2026}.
\section*{Acknowledgements}
The author acknowledges the support of Bu-Ali Sina University.

\bibliographystyle{QCDEX2026}
\bibliography{QCDEX2026}

\end{document}